\documentclass[letterpaper]{article} 
\usepackage{aaai2027}  
\usepackage[hyphens]{url}  
\usepackage{graphicx} 
\usepackage{natbib}  
\usepackage{caption} 
\usepackage{algorithm}
\usepackage{algorithmic}
\usepackage{booktabs}
\usepackage{makecell}
\usepackage{multirow}
\usepackage{amsmath}
\usepackage{amssymb}
\usepackage{xcolor}

\newcommand{\rescell}[2]{\makecell{#1\\[-1pt]{\scriptsize\textcolor{gray}{$\pm$#2}}}}
\newcommand{\bestcell}[2]{\makecell{\textbf{#1}$^\ast$\\[-1pt]{\scriptsize\textcolor{gray}{$\pm$#2}}}}

\newtheorem{proposition}{Proposition}

\title{Base-Preserving Boundary Calibration for LLM-Enhanced Sequential Recommendation}
\author{
    Jinfeng Xu\textsuperscript{\rm 1}\corresponding,
    Zheyu Chen\textsuperscript{\rm 2},
    Ziyue Peng\textsuperscript{\rm 3},
    Zheng Lin\textsuperscript{\rm 4},
    Jing Yang\textsuperscript{\rm 5},
    Zhengru Fang\textsuperscript{\rm 3},
    Shuo Yang\textsuperscript{\rm 6},
    Jinze Li\textsuperscript{\rm 6},
    Wenhao Yuan\textsuperscript{\rm 6},
    Jian Chen\textsuperscript{\rm 6},
    Victor Leung\textsuperscript{\rm 1}\corresponding
}
\affiliations{
    \textsuperscript{\rm 1}The University of British Columbia\\
    \textsuperscript{\rm 2}Hong Kong Polytechnic University\\
    \textsuperscript{\rm 3}Hong Kong University of Science and Technology\\
    \textsuperscript{\rm 4}University of Luxembourg\\
    \textsuperscript{\rm 5}Universiti Malaya\\
    \textsuperscript{\rm 6}The University of Hong Kong\\
    jinfeng.xu@ubc.ca
}

\begin{document}

\maketitle
\begin{abstract}
LLM-derived item embeddings have become an important tool for sequential recommendation by injecting semantic knowledge that interaction logs alone cannot provide. A remaining bottleneck is not only whether language models produce useful item representations, but also how such semantic evidence should be allowed to affect the final top-$K$ decision. We show that direct auxiliary ranking losses and unrestricted semantic residuals often improve one frequency region while damaging another, because they alter a base ranker that is already well calibrated for many users. This paper proposes Base-Preserving Boundary Calibration (BPBC), a backbone-agnostic layer that calibrates only uncertain candidate orders while preserving the original LLM-enhanced recommender. BPBC learns a detached candidate utility under a bounded score budget, activates it through validation-selected frequency and margin gates, and leaves large-margin base orders unchanged by construction. The framework turns semantic adaptation into a controlled decision-boundary problem rather than another representation-learning objective. Across recurrent, bidirectional, and self-attentive sequential backbones, BPBC improves strong LLM-enhanced recommenders under a unified evaluation protocol. Diagnostics show that the gains come from boundary-local calibration and automatic risk control, not from increasing the weight of auxiliary semantic losses. Appendix can be found in code repository.
\end{abstract}

\begin{links}
\link{Code}{https://github.com/Jinfeng-Xu/BPBC}
\end{links}

\section{Introduction}

Sequential recommenders rank candidate items from a user's interaction history.
Modern backbones have progressed from recurrent and attentive session models to convolutional, self-attentive, bidirectional, contrastive, and generative sequence encoders~\citep{hidasi2015session,li2017neural,tang2018personalized,kang2018self,sun2019bert4rec,liu2021contrastive,yang2023generate}.
Despite their architectural differences, most of them still score candidates through learned item embeddings whose quality is strongly tied to interaction frequency~\citep{fang2020deep,wang2026embedding}.
Large language models offer a different source of evidence: item descriptions, attributes, and generated user archetypes can provide semantic structure before many interactions are observed.
This idea has led to a growing line of LLM-enhanced recommendation methods that align, adapt, or generate semantic item representations~\citep{harte2023leveraging,hu2024enhancing,hou2024bridging,li2024calrec,liu2024practice,ren2024representation,liu2024llmesr}.
Recent embedding-generation and archetype-grounding approaches are especially relevant because they replace sparse item IDs with language-derived representations and consistently improve sequential ranking across multiple domains~\citep{liu2024llmemb,li2026genair}.

Once an LLM-enhanced ranker produces a base score, when should additional semantic evidence change the top-$K$ decision? Our diagnostics show that hard-negative training can help rare targets while hurting head-item ordering. Prototype losses can improve validation signals without improving top-$K$ decisions, and candidate residuals can favor popular items at the expense of the tail. Prior work on tail transfer and semantic augmentation underscores the need to account for both item frequency and user preference~\citep{jang2020cities,kim2023melt,liu2024llmesr,hu2025alphafuse}.

We propose Base-Preserving Boundary Calibration (BPBC), a backbone-agnostic layer that learns candidate utility from detached features of the base ranker. These features capture base scores, score gaps, item frequency, and semantic agreement. Training uses hard candidate pools and boundary-weighted classification. At inference, BPBC bounds score corrections near the top-$K$ cutoff and preserves large-margin base orders. Auto-BPBC selects the active frequency region, margin gate, and correction budget using validation diagnostics.

Our contributions are fourfold. We identify semantic boundary miscalibration in LLM-enhanced sequential recommendation and introduce a bounded calibration layer to address it. We establish margin-preservation and editable-set guarantees that identify which candidate orders can change. Finally, we evaluate BPBC across three datasets and three backbones, using diagnostics to show when calibration helps and where ungated corrections can hurt.

\section{Related Work}

\textbf{Sequential recommendation backbones.}
Sequential recommendation models estimate a user's next action from ordered interaction histories, extending the broader neural collaborative filtering view of matching users and items in a learned latent space~\citep{he2017neural}. Early neural systems used recurrent architectures, represented by GRU4Rec~\citep{hidasi2015session}. Later work introduced convolutional and attention-based encoders, including Caser~\citep{tang2018personalized}, NARM~\citep{li2017neural}, SASRec~\citep{kang2018self}, and BERT4Rec~\citep{sun2019bert4rec}. Recent studies further explore contrastive augmentation and generative sequence modeling~\citep{liu2021contrastive,yang2023generate}, while surveys emphasize that evaluation, negative sampling, and item-frequency effects can substantially change observed gains~\citep{fang2020deep,wang2026embedding}. These models differ in how they encode the user history, but most still score candidates by matching a user state with item embeddings. CAMMSR models category-dependent modality preferences in sequential recommendation~\citep{xu2026cammsr}. Other recommender architectures improve representations through intermediate multimodal fusion, item--item graph construction, or node-specific propagation depth~\citep{xu2026take,xu2026iimrec,xu2026ntcf}. BPBC treats these backbones as base rankers and calibrates their candidate boundary after the base score is computed.

\textbf{LLM-enhanced item representations.}
Language-based recommendation methods use pretrained language models to reduce the sparsity and semantic limitations of ID embeddings. Early practice-oriented systems encode item text or prompts and inject these representations into conventional recommenders~\citep{harte2023leveraging,hou2024bridging,liu2024practice}. Other work aligns language and recommendation spaces through contrastive or instruction-driven objectives~\citep{hu2024enhancing,ren2024representation,li2024calrec}. LLMEmb fine-tunes an LLM with attribute-level contrastive learning and adapts the resulting item embeddings to sequential recommendation~\citep{liu2024llmemb}. GenAIR argues that item identity is also shaped by target audiences, generates archetypal user descriptions, and calibrates the item semantic space with co-occurrence signals~\citep{li2026genair}. LLM-ESR and AlphaFuse further show that language embeddings can support long-tail recommendation and ID-language fusion when the semantic space is handled carefully~\citep{liu2024llmesr,hu2025alphafuse}. Training-free semantic initialization has also been explored for multimodal user representations~\citep{xu2026well}. These methods mainly improve the representation function $i\mapsto e_i$. BPBC addresses a different layer of the pipeline: the user-conditioned decision boundary induced by $s_0(u,i)$.

\textbf{Long-tail recommendation and semantic augmentation.}
Long-tail recommenders often try to transfer information from popular items to rare items or regularize sparse representations. Representative approaches infer contextual tail-item embeddings, jointly enhance sparse users and items, or use semantic representations to compensate for missing interactions~\citep{jang2020cities,kim2023melt,liu2024llmesr}. Recent LLM-enhanced recommendation studies commonly compare CITIES, MELT, RLMRec, LLMInit, LLM-ESR, LLMEmb, AlphaFuse, and related semantic representation models under shared sequential recommendation protocols~\citep{ren2024representation,liu2024llmemb,hu2025alphafuse,li2026genair}. The reported trend is clear: language-derived item semantics often outperform interaction-only tail handling. Our diagnostic experiments add a complementary observation. Tail-oriented auxiliary signals may improve rare-item buckets but still reduce aggregate top-$K$ quality if they disturb high-confidence head rankings. This motivates a calibration rule that separates useful boundary corrections from harmful global score shifts.

\textbf{Calibration, reranking, and constrained adaptation.}
Reranking methods improve a candidate list after a base model has generated scores. Classical learning-to-rank models learn pairwise or listwise scoring functions from labeled preferences, including neural pairwise ranking and boosted tree rankers~\citep{burges2005learning,burges2010ranknet}. Calibration methods such as Platt scaling and empirical probability calibration adjust score interpretability without necessarily changing ranking order~\citep{platt1999probabilistic,niculescu2005predicting}. These lines show that post-score adaptation is useful, but they do not directly address how semantic residuals should be allowed to alter a strong LLM-enhanced top-$K$ recommender. LLM-based rankers demonstrate that language models can act directly on candidate lists~\citep{luo2025recranker}, but this flexibility is not automatically desirable when the first-stage recommender already captures reliable behavioral evidence. For LLM-enhanced recommendation, such freedom is risky because semantic similarity, item frequency, and behavioral preference are related but not identical. BRAVE uses ranking margins to allocate training-time reflection in recommendation agents~\citep{xu2026reflection}. BPBC differs from ordinary reranking in three aspects. The calibrator is trained from detached base features, so its loss cannot reshape the base encoder. Its prediction-time correction is clipped, which preserves large-margin orders. Its gate is selected from validation risk diagnostics, which prevents a correction useful for one frequency region from being applied everywhere.

\section{Preliminaries}

Let $\mathcal{I}$ be the item set and $x_u=(i_1,\ldots,i_T)$ be the interaction sequence of user $u$.
A sequential recommender learns a user-state encoder $f_\theta$ and item representations $e_i$.
For a candidate item $i$, the base score is:
\begin{equation}
    s_0(u,i)= f_\theta(x_u)^\top e_i .
\end{equation}

In an LLM-enhanced recommender, $e_i$ is obtained from textual or generated item semantics rather than from an ID table alone.
For example, LLMEmb adapts LLM item embeddings into the recommendation space, while GenAIR builds item representations from metadata and generated archetypal user descriptions and adds a small co-occurrence calibration objective. The evaluation target is top-$K$ ranking, measured by NDCG@10~\citep{jarvelin2002cumulated} and HR@10.
Only candidates near the decision boundary can affect these metrics.
If a positive item is far below the top-$K$ region, a small correction cannot rescue it; if a candidate is already confidently ranked, a correction is unnecessary and may be harmful.
This observation is the basis for the boundary-local design of BPBC.

\section{Methodology}
\begin{figure*}[t]
    \centering
    \includegraphics[width=0.95\linewidth]{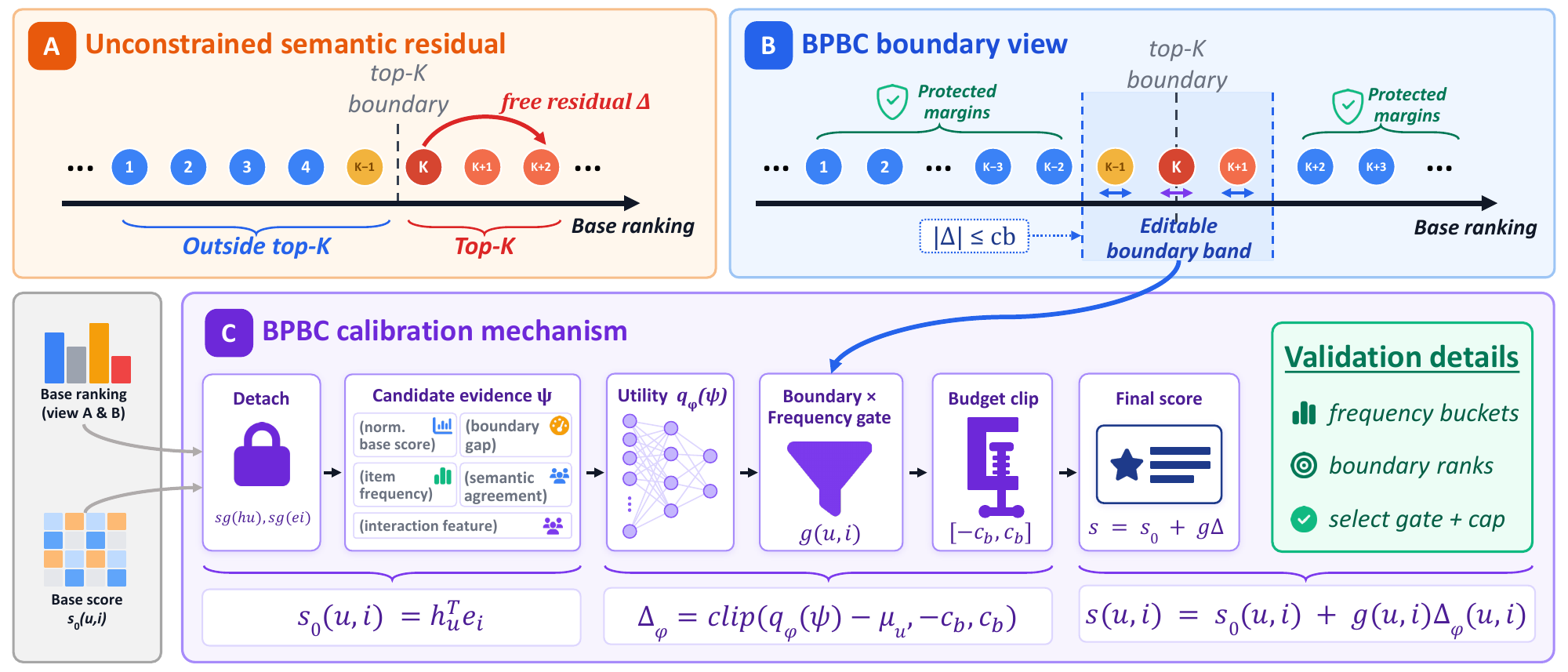}
    \caption{Overview of BPBC as a bounded interface between semantic evidence and top-$K$ decisions.}
    \label{fig:overview}
\end{figure*}

Figure~\ref{fig:overview} summarizes BPBC as a constrained interface between semantic residual evidence and the top-$K$ boundary.

\subsection{From Representation Learning to Boundary Calibration}

Let $x_u=(i_1,\ldots,i_T)$ be the history of user $u$.
An LLM-enhanced sequential recommender first builds item representations $e_i$ from language-derived features and then computes a base score:
\begin{equation}
    s_0(u,i)=h_u^\top e_i,\qquad h_u=f_\theta(x_u).
\end{equation}

Recent LLM-enhanced recommenders improve $e_i$ through semantic alignment, generated user or item descriptions, contrastive adaptation, or co-occurrence-aware calibration.
BPBC does not prescribe or replace this representation objective.
Instead, it asks whether the final top-$K$ decision should be locally calibrated after $s_0$ is available.

The calibrator is designed around three requirements.
It should be \emph{base preserving}, so confident base orders are not overwritten.
It should be \emph{boundary local}, because under bounded corrections only near-cutoff candidates can change top-$K$ membership.
It should be \emph{risk adaptive}, because different catalog and backbone conditions can expose different frequency regions where correction is useful.
BPBC instantiates these requirements through a detached utility head, a bounded correction budget, and a validation-selected gate.

\subsection{Bounded Candidate Utility}

For user $u$, let $\mathcal{C}_u$ be a candidate pool containing the ground-truth next item and hard negatives selected by the base score from a larger sampled pool.
For each candidate $i\in\mathcal{C}_u$, BPBC computes a detached feature vector:
\begin{equation}
    \psi(u,i)=
    [\hat{s}_0(u,i),\; b(u,i),\; \rho(i),\; a(u,i),\; \hat{s}_0(u,i)a(u,i)] ,
\end{equation}
where all terms are computed with stop-gradient from the base scoring path.
The normalized base score is $\hat{s}_0(u,i)=(s_0(u,i)-\mu^s_u)/(\sigma^s_u+\epsilon)$ inside $\mathcal{C}_u$.
The boundary gap is $b(u,i)=s_0(u,i^\star)-s_0(u,i)$, where $i^\star=\arg\max_{j\in\mathcal{C}_u}s_0(u,j)$.
The frequency statistic is $\rho(i)=\log(1+\mathrm{pop}(i))$ after min-max normalization on the training catalog.
The semantic agreement is:
\begin{equation}
    a(u,i)=
    \cos\!\left(W_h\,\mathrm{sg}(h_u),\; W_e\,\mathrm{sg}(e_i)\right),
\end{equation}
where $\mathrm{sg}(\cdot)$ is stop-gradient and $W_h,W_e$ are lightweight projection matrices.
The calibrator $q_\phi$ maps $\psi(u,i)$ to a scalar utility.
To prevent the utility from acting as an unconstrained reranker, BPBC centers and clips it:
\begin{equation}
    \Delta_\phi(u,i)=
    \mathrm{clip}\big(q_\phi(\psi(u,i))-\mu_u,\; -c(i),\; c(i)\big),
    \label{eq:bounded-delta}
\end{equation}
where $\mu_u$ is the mean utility over the active candidate set and $c(i)$ is a correction budget.
In implementation, $c(i)$ is not a free item-specific parameter.
It is a bucket-level budget selected from a small validation set:
\begin{equation}
    c(i)=c_b,\quad
    b=\mathrm{bucket}(\rho(i)),
\end{equation}
for candidates whose frequency bucket is activated by $g(u,i)$, and the correction is zero otherwise through the gate.
When a tail probe is enabled, it uses its own smaller budget $c_{\mathrm{tail}}$; all other candidates keep the base score.
The final score is:
\begin{equation}
    s(u,i)=s_0(u,i)+g(u,i)\Delta_\phi(u,i).
    \label{eq:final-score}
\end{equation}

Here $g(u,i)$ is a product of boundary and frequency gates $g(u,i) =\mathbb{I}\!\left[r_{\mathrm{low}} \le r_0(u,i)\le r_{\mathrm{high}}\right] \mathbb{I}\!\left[\rho_{\mathrm{min}}\le \rho(i)\le \rho_{\mathrm{max}}\right]$. Here $r_0(u,i)$ is the base rank in the hard pool or candidate boundary set.
Auto-BPBC selects $(r_{\mathrm{low}},r_{\mathrm{high}},\rho_{\mathrm{min}},\rho_{\mathrm{max}},c_b)$ on validation data.


\subsection{Boundary-Weighted Training}

The calibrator is trained by asking whether it can identify the positive item within a hard candidate pool without sending calibration gradients into the base encoder.
The base recommender is still optimized by its original recommendation loss; the BPBC loss only updates the detached candidate utility head and its projection layers.
For positive item $i_u^+$, the candidate loss is:
\begin{equation}
    \ell_u=
    -\log
    \frac{
    \exp((s_0(u,i_u^+)+g(u,i_u^+)\Delta_\phi(u,i_u^+))/\tau)
    }{
    \sum_{j\in\mathcal{C}_u}
    \exp((s_0(u,j)+g(u,j)\Delta_\phi(u,j))/\tau)
    } .
\end{equation}

Not every training instance should receive the same calibration pressure.
If the positive item already dominates the hard pool, the base ranker needs no help.
If it is far below many negatives, a bounded correction is unlikely to rescue it.
We therefore weight each instance by the positive item's base rank $r_u$ in $\mathcal{C}_u$:
\begin{equation}
    \omega_u=
    \sigma\!\left(\frac{r_u-r_{\mathrm{low}}}{t_r}\right)
    \sigma\!\left(\frac{r_{\mathrm{high}}-r_u}{t_r}\right).
\end{equation}

The complete objective is:
\begin{equation}
    \mathcal{L}=
    \mathcal{L}_{\mathrm{base}}
    +\alpha
    \frac{\sum_u \omega_u\ell_u}{\sum_u \omega_u+\epsilon}
    +\lambda_\Delta \sum_{u,i\in\mathcal{C}_u}\Delta_\phi(u,i)^2 .
\end{equation}

The base loss remains the main training signal.
The calibration term supplies a small, localized ranking pressure at the boundary.

\subsection{Validation-Gated Auto-BPBC}

A fixed correction range is not reliable in open-domain recommendation.
Catalogs differ in frequency concentration, sequence sparsity, and the location of boundary errors, so the same residual budget can help one regime while hurting another.
Auto-BPBC therefore trains a broad detached probe, exports validation details by frequency bucket and boundary rank, and chooses the final gate before retraining from scratch. For a candidate gate-budget pair $(g,c)$ and validation bucket $b$, let $N_b=\Delta\mathrm{NDCG@10}_b$ and $H_b=\Delta\mathrm{HR@10}_b$:
\begin{align}
    U_b(g,c)
    =&\; N_b+\lambda_h H_b \notag\\
    &-\beta_n[\eta_n-N_b]_+
     -\beta_h[\eta_h-H_b]_+ .
    \label{eq:gate-utility}
\end{align}

Here $[\cdot]_+=\max(0,\cdot)$, and $\eta_n,\eta_h$ are small risk tolerances.
The selector aggregates the bucket utility by validation mass $\pi_b$:
\begin{equation}
    U(g,c)=\sum_b \pi_b U_b(g,c).
    \label{eq:gate-objective}
\end{equation}

It then chooses the active frequency range, boundary window, correction cap, and optional tail branch by maximizing $U(g,c)$ over a small candidate set.
In practice, this set contains a few boundary windows, frequency gates, and score caps rather than a dense hyper-parameter search; the exact ranges are reported in the \textbf{Supplementary Material}.
No test-set statistic is used. This makes BPBC a validation-controlled calibration framework rather than a manually tuned residual module. \textbf{Supplementary Material} provides an algorithm (Algorithm~\ref{alg:bpbc}) that summarizes the training, validation selection, and final retraining procedure.

\section{Principle and Guarantees}

BPBC follows a conservative principle: auxiliary semantic evidence may refine ambiguous candidate orders, but it should not be able to overturn decisions that the base ranker makes with a sufficiently large margin.
This section states the resulting guarantees; full proofs and additional discussion are provided in the \textbf{Supplementary Material}.

\begin{proposition}[Pairwise Order Preservation]
Let $s(u,i)=s_0(u,i)+g(u,i)\Delta_\phi(u,i)$, where $0\le g(u,i)\le 1$ and $|\Delta_\phi(u,i)|\le c(i)$.
For two candidates $i$ and $j$, if:
\begin{equation}
    s_0(u,i)-s_0(u,j)>c(i)+c(j),
\end{equation}
then $s(u,i)>s(u,j)$ for any output of the calibration head.
\end{proposition}

\begin{proposition}[Top-$K$ Boundary Locality]
For user $u$, suppose every item above the base top-$K$ cutoff has a base-score advantage larger than $c(i)+c(j)$ over every item below the cutoff.
Then BPBC preserves the top-$K$ membership.
\end{proposition}

\begin{proposition}[Editable Crossing Set]
Let $\mathcal{A}_u$ be the base top-$K$ set and $\mathcal{B}_u$ be its complement.
After BPBC, a below-cutoff item $j\in\mathcal{B}_u$ can enter the top-$K$ set only if there exists an above-cutoff item $i\in\mathcal{A}_u$ such that:
\begin{equation}
    s_0(u,i)-s_0(u,j)\le c(i)+c(j),
\end{equation}
and at least one of the two candidates is activated by the calibration gate.
\end{proposition}

These guarantees are intentionally conservative.
They do not imply that calibration is always beneficial; instead, they specify which orders BPBC is allowed to edit and which crossing events can change a top-$K$ metric.
The correction cap creates an editable boundary around the base ranking, while large-margin orders are protected by construction.
The validation gate then decides where this editable boundary should be active.
This separates BPBC from unconstrained reranking: the method learns a residual decision rule, but the residual is tied to a formal margin budget.

\textbf{Why detachment is part of the principle.}
The guarantees use $s_0$ as a stable reference ranking.
If the auxiliary candidate loss updates the base encoder, then the reference score itself changes and the margin budget no longer protects the original ordering.
Thus, BPBC computes calibration features with stop-gradient from the base sequence encoder and item adapter.
The calibration branch can use semantic agreement, frequency, and margin features, but it cannot reshape the base representation geometry through its auxiliary loss.

\textbf{Why gates should be validation-selected.}
A bounded residual limits how far scores can move, but it does not determine where movement is useful.
Frequency and boundary gates therefore act as validation-risk controls.
Auto-BPBC treats each frequency and margin region as a validation unit, selects regions where gains exceed risk penalties, and retrains the final model without using test statistics.
The selected gate is thus a model-selection component rather than a hand-coded popularity rule.

\section{Experiments}


\subsection{Experimental Settings}

\textbf{Datasets and backbones.}
Following common practice in LLM-enhanced sequential recommendation~\citep{liu2024llmemb,hu2025alphafuse,li2026genair}, we evaluate on Yelp and two Amazon review domains~\citep{mcauley2015image}.
The backbones are \textbf{GRU4Rec}~\citep{hidasi2015session}, \textbf{BERT4Rec}~\citep{sun2019bert4rec}, and \textbf{SASRec}~\citep{kang2018self}, which cover recurrent, bidirectional Transformer, and unidirectional self-attention sequential recommenders.
All models are evaluated by HR@10 and NDCG@10. Table~\ref{tab:data-statistics} summarizes all datasets used throughout the evaluation.

\noindent \textbf{Baselines.}
We compare with the backbone-only model and a broad set of published sequential recommendation baselines: \textbf{CITIES}~\citep{jang2020cities}, \textbf{MELT}~\citep{kim2023melt}, \textbf{RLMRec} and \textbf{LLMInit}~\citep{ren2024representation}, \textbf{LLM-ESR}~\citep{liu2024llmesr}, \textbf{LLMEmb}~\citep{liu2024llmemb}, \textbf{AlphaFuse}~\citep{hu2025alphafuse}, and \textbf{GenAIR}~\citep{li2026genair}.
This baseline set covers classical long-tail adaptation, LLM-based item embedding generation, semantic representation learning, and recent ID-language fusion.

\noindent \textbf{Implementation.}
All semantic models share a frozen LLM pipeline for fair comparison. For each item, metadata are linearized into an instruction-style profile; the LLM generates a target user description. We extract the average hidden states from both the metadata prompt and the generated text, reduce them via PCA, concatenate to a 768‑D vector, and project it to the backbone size via a lightweight adapter (details in \textbf{Supplementary Material}). Calibration features use stop‑gradient from the base encoder and adapter, so auxiliary loss only updates the utility head. We select the best validation checkpoint within 50 epochs. All methods share splits, backbone size, early stopping, and model selection; method‑specific hyperparameters follow original papers or are tuned on validation. Auto‑BPBC selects frequency gate, boundary window, and correction cap from validation detail files and retrains from scratch. Training uses $m=16$ hard negatives from a pool of $M=128$ (temperature $\tau=1.0$), while evaluation ranks the full catalog. Additional checks ( $M \in\{64,128,256\}, m \in \{8,16,32\}, \tau \in\{0.8,1.0,1.2\})$ do not affect conclusions, so main tables use the default pool. Results are mean ± std over 5 seeds; significance is via two-sided paired seed-level $t$-test against the strongest semantic baseline per dataset-backbone block. All experiments ran on an RTX PRO 6000D GPU.

\begin{table}[t]
\centering
\small
\setlength{\tabcolsep}{4.2pt}
\begin{tabular}{lrrrr}
\toprule
Dataset & Users & Items & Inter. & Avg. Len. \\
\midrule
Yelp & 30.4K & 20.0K & 316.4K & 10.4 \\
Beauty & 22.4K & 12.1K & 198.5K & 8.9 \\
Fashion & 18.7K & 9.7K & 155.8K & 8.3 \\
\bottomrule
\end{tabular}
\caption{Dataset statistics after preprocessing.}
\label{tab:data-statistics}
\end{table}

\subsection{Overall Performance}

\begin{table*}[t]
\centering
\scriptsize
\begin{tabular}{@{}lllcccccccccc@{}}
\toprule
Dataset & Backbone & Metric & Base & CITIES & MELT & RLMRec & LLMInit & LLM-ESR & LLMEmb & AlphaFuse & GenAIR & BPBC \\
\midrule
\multirow{11.5}{*}{\makecell[c]{Yelp}} & \multirow{3}{*}{GRU4Rec} & HR@10 & \rescell{0.4561}{.0026} & \rescell{0.4579}{.0028} & \rescell{0.4660}{.0030} & \rescell{0.4510}{.0027} & \rescell{0.4976}{.0035} & \rescell{0.5228}{.0040} & \rescell{0.5228}{.0040} & \rescell{0.5269}{.0042} & \rescell{0.5399}{.0091} & \bestcell{0.5529}{.0075} \\
& & NDCG@10 & \rescell{0.2560}{.0021} & \rescell{0.2558}{.0022} & \rescell{0.2629}{.0023} & \rescell{0.2573}{.0022} & \rescell{0.2914}{.0030} & \rescell{0.3071}{.0036} & \rescell{0.3072}{.0036} & \rescell{0.3145}{.0037} & \rescell{0.3180}{.0044} & \bestcell{0.3274}{.0038} \\ \cmidrule{2-13}
& \multirow{3}{*}{BERT4Rec} & HR@10 & \rescell{0.5207}{.0032} & \rescell{0.5150}{.0030} & \rescell{0.6089}{.0042} & \rescell{0.5255}{.0031} & \rescell{0.5414}{.0030} & \rescell{0.5775}{.0035} & \rescell{0.6065}{.0038} & \rescell{0.6441}{.0025} & \rescell{0.6782}{.0011} & \bestcell{0.6914}{.0016} \\ 
& & NDCG@10 & \rescell{0.2958}{.0025} & \rescell{0.2938}{.0024} & \rescell{0.3674}{.0032} & \rescell{0.3032}{.0025} & \rescell{0.3135}{.0023} & \rescell{0.3461}{.0028} & \rescell{0.3808}{.0030} & \rescell{0.4006}{.0019} & \rescell{0.4278}{.0012} & \bestcell{0.4352}{.0017} \\ \cmidrule{2-13}
& \multirow{3}{*}{SASRec} & HR@10 & \rescell{0.5798}{.0047} & \rescell{0.5688}{.0045} & \rescell{0.6107}{.0041} & \rescell{0.5787}{.0044} & \rescell{0.6151}{.0038} & \rescell{0.5793}{.0042} & \rescell{0.6333}{.0035} & \rescell{0.6498}{.0030} & \rescell{0.6634}{.0035} & \bestcell{0.6808}{.0018} \\
& & NDCG@10 & \rescell{0.3459}{.0030} & \rescell{0.3404}{.0029} & \rescell{0.3646}{.0028} & \rescell{0.3446}{.0029} & \rescell{0.3711}{.0026} & \rescell{0.3414}{.0027} & \rescell{0.3980}{.0024} & \rescell{0.4011}{.0022} & \rescell{0.4137}{.0027} & \bestcell{0.4275}{.0020} \\
\midrule
\multirow{11.5}{*}{\makecell[c]{Beauty}} & \multirow{3}{*}{GRU4Rec} & HR@10 & \rescell{0.3601}{.0010} & \rescell{0.2401}{.0015} & \rescell{0.3619}{.0012} & \rescell{0.3608}{.0011} & \rescell{0.4236}{.0018} & \rescell{0.4659}{.0020} & \rescell{0.4406}{.0019} & \rescell{0.4681}{.0021} & \rescell{0.5007}{.0022} & \bestcell{0.5157}{.0025} \\
& & NDCG@10 & \rescell{0.2190}{.0013} & \rescell{0.1347}{.0011} & \rescell{0.2079}{.0014} & \rescell{0.2208}{.0013} & \rescell{0.2490}{.0017} & \rescell{0.2879}{.0019} & \rescell{0.2755}{.0018} & \rescell{0.2931}{.0019} & \rescell{0.3212}{.0016} & \bestcell{0.3298}{.0019} \\ \cmidrule{2-13}
& \multirow{3}{*}{BERT4Rec} & HR@10 & \rescell{0.4035}{.0010} & \rescell{0.4011}{.0012} & \rescell{0.4776}{.0018} & \rescell{0.4070}{.0011} & \rescell{0.4882}{.0020} & \rescell{0.4851}{.0020} & \rescell{0.4539}{.0018} & \rescell{0.5699}{.0028} & \rescell{0.6012}{.0031} & \bestcell{0.6130}{.0030} \\
& & NDCG@10 & \rescell{0.2346}{.0022} & \rescell{0.2318}{.0021} & \rescell{0.2938}{.0024} & \rescell{0.2369}{.0022} & \rescell{0.3012}{.0023} & \rescell{0.2894}{.0022} & \rescell{0.2639}{.0021} & \rescell{0.3713}{.0026} & \rescell{0.3925}{.0026} & \bestcell{0.4012}{.0028} \\ \cmidrule{2-13}
& \multirow{3}{*}{SASRec} & HR@10 & \rescell{0.4281}{.0018} & \rescell{0.2201}{.0014} & \rescell{0.4228}{.0019} & \rescell{0.4133}{.0018} & \rescell{0.5135}{.0028} & \rescell{0.4829}{.0024} & \rescell{0.4913}{.0025} & \rescell{0.5449}{.0030} & \rescell{0.5794}{.0040} & \bestcell{0.5919}{.0035} \\
& & NDCG@10 & \rescell{0.2787}{.0011} & \rescell{0.1300}{.0010} & \rescell{0.2552}{.0012} & \rescell{0.2636}{.0011} & \rescell{0.3266}{.0013} & \rescell{0.2811}{.0011} & \rescell{0.2900}{.0012} & \rescell{0.3453}{.0015} & \rescell{0.3747}{.0012} & \bestcell{0.3816}{.0015} \\
\midrule
\multirow{11.5}{*}{\makecell[c]{Fashion}} & \multirow{3}{*}{GRU4Rec} & HR@10 & \rescell{0.3890}{.0010} & \rescell{0.3861}{.0010} & \rescell{0.3959}{.0011} & \rescell{0.3946}{.0011} & \rescell{0.4020}{.0012} & \rescell{0.4470}{.0013} & \rescell{0.4389}{.0013} & \rescell{0.4334}{.0012} & \rescell{0.4671}{.0011} & \bestcell{0.4830}{.0014} \\
& & NDCG@10 & \rescell{0.2225}{.0008} & \rescell{0.2187}{.0008} & \rescell{0.2322}{.0009} & \rescell{0.2375}{.0010} & \rescell{0.2297}{.0009} & \rescell{0.2661}{.0011} & \rescell{0.2656}{.0011} & \rescell{0.2556}{.0010} & \rescell{0.2807}{.0014} & \bestcell{0.2931}{.0017} \\ \cmidrule{2-13}
& \multirow{3}{*}{BERT4Rec} & HR@10 & \rescell{0.4504}{.0035} & \rescell{0.4753}{.0038} & \rescell{0.4725}{.0036} & \rescell{0.4568}{.0034} & \rescell{0.4714}{.0035} & \rescell{0.5241}{.0022} & \rescell{0.5060}{.0024} & \rescell{0.5103}{.0023} & \rescell{0.5363}{.0008} & \bestcell{0.5501}{.0011} \\
& & NDCG@10 & \rescell{0.2694}{.0019} & \rescell{0.3050}{.0022} & \rescell{0.2841}{.0020} & \rescell{0.2992}{.0021} & \rescell{0.2692}{.0019} & \rescell{0.3297}{.0017} & \rescell{0.3161}{.0018} & \rescell{0.3143}{.0017} & \rescell{0.3328}{.0006} & \bestcell{0.3426}{.0010} \\ \cmidrule{2-13}
& \multirow{3}{*}{SASRec} & HR@10 & \rescell{0.4311}{.0028} & \rescell{0.4282}{.0028} & \rescell{0.4241}{.0026} & \rescell{0.4361}{.0029} & \rescell{0.4496}{.0030} & \rescell{0.4695}{.0032} & \rescell{0.5108}{.0027} & \rescell{0.4899}{.0030} & \rescell{0.5335}{.0015} & \bestcell{0.5489}{.0018} \\
& & NDCG@10 & \rescell{0.2869}{.0015} & \rescell{0.2865}{.0015} & \rescell{0.2688}{.0014} & \rescell{0.2891}{.0015} & \rescell{0.2681}{.0014} & \rescell{0.2826}{.0015} & \rescell{0.3222}{.0012} & \rescell{0.2934}{.0015} & \rescell{0.3373}{.0005} & \bestcell{0.3495}{.0012} \\
\bottomrule
\end{tabular}
\caption{Overall performance across domains, backbones, and representative baselines. The symbol $^\ast$ indicates $p<0.05$ under a two-sided paired seed-level $t$-test against the strongest semantic baseline in the same block.}
\label{tab:overall-genair-protocol}
\end{table*}

Table~\ref{tab:overall-genair-protocol} shows that BPBC obtains the strongest result in every dataset-backbone block under the reported protocol while keeping the underlying sequential encoder unchanged.
The improvement holds for recurrent, bidirectional Transformer, and unidirectional self-attention backbones, which suggests that the contribution is not tied to a particular encoder architecture.
The magnitude varies across domains and backbones: stronger base rankers leave fewer uncertain candidates near the cutoff, so the bounded correction naturally has less room to act.
This pattern is consistent with a boundary-local correction rather than a global reranking effect.
The method is complementary to semantic representation learning: it determines how residual semantic evidence is allowed to influence the final decision boundary.

\subsection{Stability and Domain-Adaptive Gates}

The SASRec results in Table~\ref{tab:overall-genair-protocol} are averaged over five random seeds.
On Yelp, the strongest semantic baseline reaches 0.4137$\pm$0.0027 NDCG@10 and 0.6634$\pm$0.0035 HR@10, while BPBC reaches 0.4275$\pm$0.0020 and 0.6808$\pm$0.0018.
The gain is therefore unlikely to be a single-run artifact: the mean improves and the variance remains comparable to, or smaller than, the base semantic ranker.
This is important for a calibration method, because an unstable correction would appear as large seed-to-seed fluctuation even when its average score is high.

\begin{table}[t]
\centering
\small
\setlength{\tabcolsep}{4.5pt}
\begin{tabular}{@{}llccc@{}}
\toprule
Dataset & Metric & GenAIR & Fixed & Auto \\
\midrule
\multirow{2}{*}{Yelp}
& NDCG@10 & 0.4137 & 0.4243 & \textbf{0.4275} \\
& HR@10 & 0.6634 & 0.6735 & \textbf{0.6808} \\
\midrule
\multirow{2}{*}{Beauty}
& NDCG@10 & 0.3747 & 0.3736 & \textbf{0.3816} \\
& HR@10 & 0.5794 & 0.5779 & \textbf{0.5919} \\
\midrule
\multirow{2}{*}{Fashion}
& NDCG@10 & 0.3373 & 0.3394 & \textbf{0.3495} \\
& HR@10 & 0.5335 & 0.5374 & \textbf{0.5489} \\
\bottomrule
\end{tabular}
\caption{Validation-selected gates on SASRec.}
\label{tab:crossdata}
\end{table}

Table~\ref{tab:crossdata} separates a fixed transferred gate from validation-selected gates.
The fixed policy is already useful in some cases, but it is not uniformly reliable because the harmful boundary region can shift with the catalog frequency spectrum and backbone errors.
Auto-BPBC addresses this by selecting the active frequency range and correction budget from validation details before retraining the final model. The transferable object is therefore the boundary-calibration principle, not a universal popularity threshold.

\begin{table}[t]
\centering
\small
\setlength{\tabcolsep}{3.6pt}
\begin{tabular}{lccc}
\toprule
Dataset & Active candidates & Boundary & Cap \\
\midrule
Yelp & pop $\ge 20$ + tail probe & 1--10 & 0.60 \\
Beauty & pop $\ge 40$ & 1--10 & 0.40 \\
Fashion & pop $\ge 40$ + tail probe & 1--10 & 0.60 \\
\bottomrule
\end{tabular}
\caption{Selected frequency gates and correction budgets produced from validation details.}
\label{tab:selected-gates}
\end{table}

Table~\ref{tab:selected-gates} gives the resulting gates.
The selected policies differ across datasets, but they follow the same structure: the main correction is assigned to regions where validation details show positive boundary utility, and the tail branch is kept weak when low-frequency candidates are fragile. This behavior is consistent with BPBC's role as a validation-risk controller rather than a manually fixed popularity rule.

\begin{figure}[t]
\centering
\includegraphics[width=0.96\linewidth]{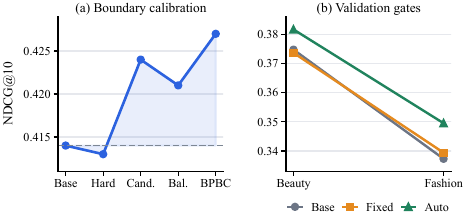}
\caption{Calibration diagnostics showing how boundary-aware correction differs from stronger auxiliary losses.}
\label{fig:bpbc-diagnostics}
\end{figure}

\subsection{Ablation and Mechanistic Diagnosis}

\begin{figure}[t]
\centering
\includegraphics[width=0.96\linewidth]{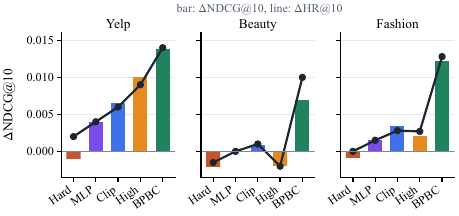}
\caption{Ablation of BPBC components on SASRec, reported as changes over the semantic base ranker.}
\label{fig:ablation-all}
\end{figure}

\begin{figure}[t]
\centering
\includegraphics[width=0.96\linewidth]{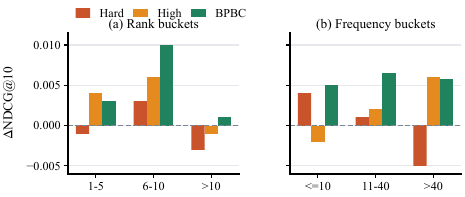}
\caption{Bucket-level diagnosis of where auxiliary evidence helps or harms the final ranking.}
\label{fig:bucket-mechanism}
\end{figure}

Figure~\ref{fig:ablation-all} and Figure~\ref{fig:bpbc-diagnostics} separate the signal from the mechanism that uses it.
In the ablation figures, \emph{Hard} denotes a shared-encoder hard-negative candidate loss, \emph{MLP} denotes a detached candidate utility without boundary gates or score clipping, \emph{Clip} adds bounded residual clipping without validation-selected gates, and \emph{High} uses a larger candidate-calibration budget.
Hard-negative candidates contain useful information, as indicated by the HR@10 increase under direct hard-negative CE.
However, directly updating the shared encoder with this loss lowers NDCG@10, which means the model pushes some positives into the top-10 while disturbing their order.
The detached MLP reranker and clipping-only variant are safer than direct auxiliary training, but they remain unstable across datasets because they do not decide where the correction should be active.
High-cap calibration is strong in one domain but becomes harmful in another, which shows that a larger score budget is not a generally valid explanation for the gains.
BPBC is the only variant that gives positive NDCG@10 and HR@10 changes on all three datasets, because it combines detached candidate utility, a bounded score budget, and validation-selected boundary gates.
Figure~\ref{fig:bucket-mechanism} further shows the locality of this effect.
The largest BPBC gain appears in the rank 6--10 boundary region, where the base ranker has already placed the target close to the cutoff.
For frequency buckets, BPBC avoids the two common failures of earlier variants: direct hard-negative training improves low-frequency items but damages popular ones, while high-cap calibration helps popular items but suppresses low-frequency targets.
This supports the view that BPBC is not merely an extra auxiliary loss; it is a constrained decision rule for where auxiliary evidence is allowed to change the final ranking.

\subsection{Hyper-parameter Analysis}

\begin{figure}[!t]
\centering
\includegraphics[width=0.96\linewidth]{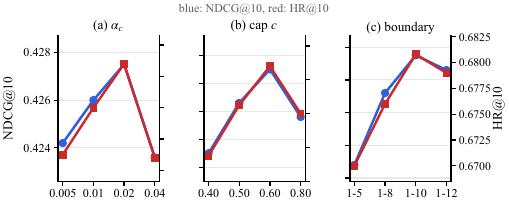}
\caption{One-factor sensitivity of BPBC to calibration weight, correction cap, and boundary width.}
\label{fig:hyperparam}
\end{figure}
Figure~\ref{fig:hyperparam} reports a sensitivity study rather than comparing configurations. Calibration weight $\alpha_c$ controls how the detached candidate utility is learned. Insufficient calibration weight under-corrects boundary mistakes, whereas excessive weight prioritizes auxiliary candidate signals over the base ranker. The correction cap follows a tradeoff: increasing the cap improves HR, but the best NDCG occurs at a moderate budget because the ordering of top-ranked items is sensitive to over-correction. The boundary window is not monotonic. A narrow window misses near-boundary candidates, whereas a broad window weakens the locality principle. These trends support an interpretation of BPBC: the semantic correction needs enough capacity to adjust orders, but its optimization and score budget should remain local.

\begin{table}[!t]
\centering
\small
\resizebox{\columnwidth}{!}{%
\begin{tabular}{lcccc}
\toprule
\textbf{Metric} & \textbf{SASRec} & \textbf{LLMEmb} & \textbf{GenAIR} & \textbf{BPBC} \\
\midrule
Trainable Params. & 5.72M & 26.99M & 5.95M & 6.01M \\
Inference GFLOPs  & 0.22  & 0.22   & 0.22  & 0.23 \\
\bottomrule
\end{tabular}%
}
\caption{Efficiency comparison for SASRec-based models.}
\label{tab:efficiency}
\end{table}


\textbf{Frequency and boundary behavior.}
The main failure mode of a strong semantic base ranker is not uniformly poor sequence modeling. The strongest errors concentrate in low-frequency and boundary-ranked targets. Naive tail reweighting improves neither the final top-10 order nor the head-tail tradeoff, because it changes the base objective for all affected examples. By contrast, BPBC only changes scores when a candidate is near the base decision boundary and when validation evidence supports the frequency region. This explains why it can improve the mean result without the large head-item degradation in direct tail-focused variants.

\subsection{Efficiency}

BPBC is lightweight because the expensive semantic representation step is inherited from the semantic base model and is not repeated at inference.
The additional head uses a small feature vector over candidate scores, frequency statistics, and detached semantic agreement.
In practice, calibration is applied only to a small candidate set near the base boundary.
As shown in Table~\ref{tab:efficiency}, the method changes the decision rule but not the asymptotic full-catalog scoring pipeline.

\section{Conclusion}

This paper reframes LLM-enhanced sequential recommendation as a decision-boundary calibration problem.
LLM item representations improve the base score, but additional semantic evidence should not be allowed to freely rewrite the final ranking.
BPBC addresses this by adding a detached, bounded, validation-gated correction only where the base ranker is uncertain.
The framework preserves confident base orders, adapts its correction budget from validation behavior, and applies to representative sequential backbone families.
Across recurrent, bidirectional, and self-attentive recommenders, the results show that controlled boundary calibration is more reliable than simply increasing auxiliary semantic or hard-negative loss weights.
The broader message is that language-derived representations need not replace the base ranker; they can be most useful when constrained to resolve uncertain top-$K$ decisions.

\bibliography{aaai2027}
\clearpage
\appendix
\section{Supplementary Material}

\subsection{Proof of Pairwise Order Preservation}

Let the calibrated score be
\begin{equation}
    s(u,i)=s_0(u,i)+g(u,i)\Delta_\phi(u,i),
\end{equation}
where $0\le g(u,i)\le 1$ and $|\Delta_\phi(u,i)|\le c(i)$.
For any two candidates $i$ and $j$,
\begin{align}
    s(u,i)-s(u,j)
    =&\; s_0(u,i)-s_0(u,j) \notag\\
    &+g(u,i)\Delta_\phi(u,i)-g(u,j)\Delta_\phi(u,j).
\end{align}

The worst case for preserving the order $i\succ j$ decreases $i$ by at most $c(i)$ and increases $j$ by at most $c(j)$.
Therefore,
\begin{equation}
    s(u,i)-s(u,j)
    \ge s_0(u,i)-s_0(u,j)-c(i)-c(j).
\end{equation}

If $s_0(u,i)-s_0(u,j)>c(i)+c(j)$, the right-hand side is positive, so $s(u,i)>s(u,j)$.
\hfill$\square$

\subsection{Proof of Top-$K$ Boundary Locality}

Let $\mathcal{A}_u$ be the base top-$K$ set and $\mathcal{B}_u=\mathcal{I}\setminus\mathcal{A}_u$.
Assume that for every $i\in\mathcal{A}_u$ and $j\in\mathcal{B}_u$,
\begin{equation}
    s_0(u,i)-s_0(u,j)>c(i)+c(j).
\end{equation}

By Pairwise Order Preservation, every item in $\mathcal{A}_u$ remains above every item in $\mathcal{B}_u$ after calibration.
Thus no below-cutoff item can enter the top-$K$ set, and no above-cutoff item can leave it.
The top-$K$ membership is preserved.
\hfill$\square$

\subsection{Proof of Editable Crossing Set}

Let $\mathcal{A}_u$ denote the base top-$K$ set and $\mathcal{B}_u$ its complement.
If a below-cutoff item $j\in\mathcal{B}_u$ enters the calibrated top-$K$ set, then some item $i\in\mathcal{A}_u$ must be ranked below $j$ after calibration.
Thus $s(u,j)\ge s(u,i)$.
Assume, for contradiction, that for every such pair $i,j$,
\begin{equation}
    s_0(u,i)-s_0(u,j)>c(i)+c(j),
\end{equation}
or that both candidates are inactive under the gate.
In the first case, Pairwise Order Preservation implies $s(u,i)>s(u,j)$.
In the second case, both calibrated scores equal their base scores, so the base top-$K$ order between $i$ and $j$ cannot reverse.
Both cases contradict $s(u,j)\ge s(u,i)$.
Therefore a top-$K$ crossing can occur only through a pair whose base margin is within the joint correction budget and whose gate activates at least one candidate.
\hfill$\square$

\subsection{Why Stop-Gradient Calibration Is Necessary}

The two guarantees rely on a fixed reference score $s_0$.
If the candidate calibration loss updates the sequence encoder or item adapter, then the reference score changes during training and the margin condition no longer describes the same ranking.
This is why BPBC sends the original recommendation loss to the base recommender but sends the calibration loss only to the utility head and its projection layers.
The resulting architecture separates two roles: the base model learns semantic-behavioral representations, while BPBC learns a constrained residual decision rule over detached evidence.

\subsection{Validation-Driven Gate Selection}

Auto-BPBC trains a broad probe on the training split, exports validation records by frequency bucket and base-rank region, and evaluates a small family of candidate gates and score caps.
For each gate-budget pair, the selector computes bucket-level changes in NDCG@10 and HR@10 relative to the semantic base model.
It then maximizes the risk-adjusted utility in Eq.~\eqref{eq:gate-utility} and Eq.~\eqref{eq:gate-objective}.
The selected gate is retrained from scratch on the training split.
No test-set statistic is used for gate selection.

\textbf{Candidate search space.}
The selector is intentionally restricted to a compact validation space rather than a broad hyper-parameter search.
The boundary window is chosen from a few near-cutoff ranges, such as ranks $1$--$5$, $1$--$8$, $1$--$10$, and $1$--$12$ in the candidate boundary set.
The frequency gate is selected from an all-candidate gate, high-frequency gates such as pop$\ge20$ or pop$\ge40$, and an optional weak low-frequency probe.
The correction cap is selected from a small budget set, typically $\{0.40,0.60,0.80\}$ for the main calibration branch and smaller caps such as $\{0.08,0.10\}$ for the optional tail probe.
This small search space serves two purposes: it keeps Auto-BPBC interpretable, and it reduces the risk that the final configuration is selected by validation noise.
The final reported model is always retrained from scratch after selection, and no validation detail from the test split is used.

\textbf{Selection safeguards.}
The utility in Eq.~\eqref{eq:gate-utility} penalizes bucket-level degradation instead of maximizing only the aggregate score.
Thus a gate that improves head-frequency candidates while sharply hurting low-frequency candidates can be rejected even if its overall validation average is high.
This is important for BPBC because the method is intended to allocate a correction budget, not to learn an unconstrained second-stage ranker.

\subsection{LLM Representation Construction}

This subsection specifies the semantic item representation used by all LLM-enhanced models in our experiments.
The construction is performed before recommender training and does not use validation or test interactions.

\textbf{Metadata-to-text conversion.}
Each item is associated with a metadata dictionary after standard preprocessing.
We convert this dictionary into a compact item profile by retaining descriptive fields such as title, category, brand, price, description, product attributes, location, and service attributes when available.
Identifier fields and relational or visual fields are removed, including item identifiers, co-purchase lists, co-view lists, similar-item lists, and image URLs.
Long free-text fields are truncated to control prompt length, and list-valued descriptions are flattened into a single textual span.
The resulting profile follows the template:
\begin{quote}
\textit{Based on the following attributes, identify the types of users this item would appeal to:}
\textit{\{field$_1$\} is \{value$_1$\}; $\ldots$; \{field$_m$\} is \{value$_m$\}.}
\textit{Which potential users align best with this \{item type\}?}
\end{quote}
The item type is a short domain descriptor, such as product, fashion item, beauty product, or business.
This prompt asks for user-facing semantics rather than copying item attributes, which is important because the recommender ultimately matches user intent to candidate items.

\textbf{LLM encoding.}
We use a frozen autoregressive LLM as a feature extractor.
For instruction-tuned chat models, the metadata profile is wrapped by the model's instruction format; for non-chat models, the same profile is fed directly.
Generation uses a maximum of 512 new tokens, temperature 0.6, top-$p$ 0.9, and repetition penalty 1.2.
From the final-layer hidden states, we extract two item vectors.
The input-side vector is the mean hidden state over non-padding prompt tokens.
The generation-side vector is the mean hidden state over generated tokens.
These two vectors encode complementary evidence: the first preserves the observed item metadata, while the second captures the LLM's inferred user-intent description.

\textbf{Dimensionality reduction and adapter.}
The input-side and generation-side matrices are each reduced to 384 dimensions by PCA fitted on the preprocessed catalog item set, then concatenated into a 768-dimensional vector.
A zero vector is inserted for padding and mask identifiers.
During recommender training, this item vector is frozen and passed through a lightweight adapter,
consisting of a linear projection, layer normalization, GELU activation, and a second linear projection to the backbone hidden size.
Thus BPBC and the base recommender are trained from scratch on interaction data, but the textual LLM representation itself is not fine-tuned.
The stored artifacts are the textual prompts, input-side embeddings, generation-side embeddings, and the final PCA-concatenated item embedding matrix.

\subsection{Candidate-Pool and Budget Details}

Training-time candidate pools contain the positive item and $m=16$ hard negatives selected by the base score from an $M=128$ sampled pool.
The default temperature is $\tau=1.0$.
We use these values for the main experiments because they give a sufficiently hard local ordering task without turning the auxiliary objective into a full second-stage ranker.
Small sweeps over $M\in\{64,128,256\}$, $m\in\{8,16,32\}$, and $\tau\in\{0.8,1.0,1.2\}$ produced the same qualitative ordering: weak pools under-train the calibrator, while overly hard or large pools increase the auxiliary pressure without improving the boundary-local NDCG trend.
The correction budgets reported in the main text are therefore held fixed when analyzing candidate-pool sensitivity.

\subsection{Algorithm for BPBC}
Algorithm~\ref{alg:bpbc} summarizes the training, validation selection, and final retraining procedure.

\begin{algorithm}[t]
\caption{Process of Base-Preserving Boundary Calibration}
\label{alg:bpbc}
\begin{algorithmic}[1]
\REQUIRE Training sequences $\mathcal{D}_{tr}$, validation sequences $\mathcal{D}_{val}$, LLM item embeddings, candidate pool size $M$, hard-pool size $m$, bucket-budget set $\mathcal{C}$, gate family $\mathcal{G}$.
\ENSURE Base ranker $s_0$ and calibrated score $s=s_0+g\Delta_\phi$.
\STATE Train the LLM-enhanced base recommender on $\mathcal{D}_{tr}$ and obtain $s_0(u,i)$.
\STATE Construct calibration features with stop-gradient from the base scoring path.
\STATE Build $\mathcal{C}_u$ from the positive item and top-$m$ base-scored negatives in an $M$-item pool.
\STATE Train a broad probe $q_\phi$ with detached features and boundary-weighted candidate loss.
\STATE Export validation records by frequency bucket and base-rank region.
\FOR{each gate $g\in\mathcal{G}$ and bucket budget $c_b\in\mathcal{C}$}
    \STATE Compute bucket utilities by Eq.~\eqref{eq:gate-utility} and aggregate them by Eq.~\eqref{eq:gate-objective}.
\ENDFOR
\STATE Select $(g^\star,c_b^\star)=\arg\max_{g,c_b} U(g,c_b)$ without using test data.
\STATE Train final BPBC from scratch with $(g^\star,c_b^\star)$ under the same detachment rule.
\STATE Rank by $s(u,i)=s_0(u,i)+g^\star(u,i)\Delta_\phi(u,i)$, with inactive candidates receiving zero correction.
\end{algorithmic}
\end{algorithm}

\subsection{Ablation Variant Definitions}

The ablation study is designed to separate three factors: whether the auxiliary signal updates the base encoder, whether the residual is bounded, and whether its active region is selected by validation details.
\textbf{Hard} uses a hard-negative candidate loss that sends gradients to the shared encoder.
It tests whether candidate-level supervision is useful when applied directly to the representation path.
\textbf{MLP} uses a detached candidate utility head but does not impose boundary gates or score clipping.
It tests whether detachment alone is sufficient.
\textbf{Clip} adds bounded residual clipping but keeps the active region fixed.
It tests whether a cap without validation selection can control risk.
\textbf{High} uses a larger candidate-calibration budget.
It tests whether BPBC's gains can be explained merely by increasing residual strength.
\textbf{BPBC} combines detachment, bounded correction, boundary weighting, and validation-selected gates.

\subsection{Statistical Testing and Tuning Parity}

For the main comparison table, results are reported as mean and standard deviation over five random seeds unless otherwise stated.
The significance marker is computed by a two-sided paired $t$-test over the same seed set against the strongest semantic baseline in the corresponding dataset-backbone block.
All methods use the same train, validation, and test splits; the same backbone hidden dimensions; the same maximum training horizon; and the same validation-based checkpoint selection rule.
When a baseline has published hyper-parameters for the evaluated setting, we follow them.
Otherwise, hyper-parameters are selected on the validation split using the same criterion as BPBC.
This protocol keeps the comparison focused on the calibration principle rather than on unequal access to test-set feedback.

\subsection{Relation to Classical Reranking}

Classical learning-to-rank methods such as neural pairwise rankers and LambdaMART-style boosted trees can also learn candidate-level scoring functions.
BPBC differs in its objective and interface.
It is not allowed to freely replace the base ranker; its residual is clipped by a correction budget and activated only by validation-selected boundary gates.
The ablation variants in the main text approximate the closest neural counterparts: an unconstrained detached MLP utility and a clipped utility without adaptive gates.
These variants show that candidate-level scoring alone is insufficient for stable gains.
A full tree-based reranker with a larger engineered feature set is complementary to BPBC, but it changes the problem into a general second-stage ranking comparison rather than testing whether semantic evidence can be safely injected into an existing LLM-enhanced recommender.

\subsection{Exposure and Fairness Discussion}

BPBC uses frequency gates because item frequency is a strong proxy for where semantic residuals help or hurt the base ranker.
This design should not be read as an exposure-fairness guarantee.
If validation utility is dominated by head-item improvements, a purely accuracy-oriented selector may prefer gates that preserve or strengthen head exposure.
The framework can incorporate exposure constraints by replacing the validation utility with a constrained or reweighted objective, for example by increasing the penalty for low-frequency bucket degradation or by adding an exposure regularizer to Eq.~\eqref{eq:gate-objective}.
We leave such fairness-aware gate selection to future work; the present paper focuses on accuracy-preserving boundary calibration.

\subsection{Summary of Findings}

The experiments support three conclusions.
First, LLM-based item representations remain the main source of semantic strength, and BPBC improves them without changing their training objective.
Second, auxiliary ranking signals are not automatically beneficial; they must be detached, bounded, and applied near the boundary.
Third, the active correction region should be selected from validation behavior, because the same frequency gate can have different effects across domains.
These findings match the theoretical view in the previous section: the safest semantic correction is the one whose score budget cannot overturn confident base orders.
It also clarifies the relation between BPBC and unconstrained learning-to-rank rerankers.



\end{document}